\documentclass[12pt]{article}
\usepackage[a4paper,margin=20mm]{geometry}
\usepackage{lmodern}
\usepackage{graphicx}
\graphicspath{{figures}}
\usepackage{amsmath}
\usepackage{soul}
\usepackage[colorlinks,bookmarks=true,citecolor=blue,linkcolor=red,urlcolor=magenta]{hyperref}
\usepackage{tabularx}

\title{\bfseries Two-body dissociation of {CO$_2$}$^{2+}$ via Auger-electron--Ion--Ion coincidence Experiment}
\date{\the\day.\the\month.\the\year}
\author{
	Vishnu P\thanks{\href{mailto:vishnu.p@students.iiserpune.ac.in}{vishnu.p@students.iiserpune.ac.in}} and Bhas Bapat\thanks{\href{mailto:bhas.bapat@iiserpune.ac.in}{bhas.bapat@iiserpune.ac.in}}\\
	Indian Institute of Science Education and Research Pune\\
	Homi Bhabha Road, Pune~411008, India
}

\graphicspath{{figures/}}

\begin{document}
	
	\maketitle
	\thispagestyle{empty}
\begin{abstract}
Dissociation of {CO$_2$}$^{2+}$ into the CO$^+$, O$^+$ ion pair under 4~keV electron impact on CO$_2$ is investigated with the identification of the electronic states of the transient molecular ions. The investigation involves coincidence detection of energy-selected Auger electrons using a cylindrical mirror analyzer (CMA) and the corresponding fragment ion pair, differential in one momentum component, using a time-of-flight (ToF) spectrometer. Via this triple coincidence technique, dissociation dynamics of the formation of the CO$^+$, O$^+$ pair following from both O-KLL and C-KLL Auger emissions in neutral CO$_2$, is studied. The low-lying excited states of the di-cation, triggered by O-KLL as well as C-KLL Auger transitions, are found to have metastable states. This metastability manifests in delayed two-body dissociation. Unstable di-cations are also observed for the same excited states, suggesting they are possibly from vibrational excitation of the molecular di-cation. Such two-body dissociation is observed even when the di-cation is excited above the triple ionization threshold. The kinetic energy release (KER) distribution is obtained from the distribution of the axial momentum components of the fragments under the assumption of spatial isotropy of dissociation. Based on the KER, the mapping between the excited states accessed and the dissociation limits of the CO$^+$, O$^+$ channel is investigated.
\end{abstract}

\maketitle

\section{Introduction}
Significant interest in both experimental and theoretical aspects of the properties of a molecular ion, especially when it becomes unstable against dissociation, has developed in recent decades \cite{MATHUR1993193, Ullrich_2003, ShizukaHsieh_1997, UAnkerhold_1997, MillieP_1986, ZhangDongwen_2013, HHogreve_1995, MHochlaf_1998}. Experimental studies  gained impetus by the invention of different coincidence and momentum imaging techniques \cite{ELAND_1972, CURTIS_1985, ELAND_1986, LJFrasinski_1986,Ullrich_2003, SlatteryAndrewE_2005, KSaha_2013, SSumit_2022}. Dissociation of a doubly or triply charged molecular ion of a triatomic molecule such as CO$_2$ has served as a prototypical system for such studies. Different kinds of perturbations, such as single photon \cite{RKSingh_2006}, multiphoton \cite{WuCong_2013}, electron \cite{TianCechan_1998}, low and highly charged ions \cite{PMorettoCapelle_2000,SSumit_2022_p,NeumannN_2010}, have been used to access the excited states of CO$_2$, and it has been observed that the majority of the highly excited states of CO$_2$ are unstable against dissociation. Detailed study of the dissociation dynamics have revealed the presence of different mechanisms for dissociation and even helped to draw out the deformation of the geometry of the molecular ion prior to the dissociation \cite{LaksmanJ_2012, Bapat_2007}. 

Most of the early studies were carried out without explicitly identifying the electronic state of the molecular ion prior to dissociation. Identification of the excited state and the corresponding dissociation limit can help to determine the properties of the excited energy levels and can serve as a point of comparison for different theoretical models. In the case of inner-shell ionization, the emitted Auger electron can serve as a marker of the electronic state of the di-cation. So coincidence measurements of energy selected Auger electrons and the resulting fragments can be used for studying the dissociation dynamics of di-cations selectively for different electronic states. The potential of such an experiment was initially shown with photon impact on N$_2$ \cite{EberhardtW_1987}.

Later, similar studies were carried out with photon impact on CS$_2$ \cite{UAlkemper_1996, UALKEMPER_1998, KSaha_2013_CS2}, OCS \cite{KSAHA_2014,Kaneyasu_2015}, CH$_4$ \cite{EKukk_2007,EKukk_2002}, SF$_6$ \cite{KSAHA_2020}, CO$_2$ \cite{JHDEland_2014,DCEOLIN_2004}, and with electron impact on N$_2$ \cite{EFainelli_1994,Tuo_2026}, NO \cite{EFainelli_1996}, CCl$_4$ \cite{EFainelli_2001}, and CH$_4$ \cite{Flammini_2009}.  In most cases, highly excited states are found to be unstable and dissociate into different fragments. Highly excited states dissociate mainly into atomic ions rather than smaller molecular ions after the dissociation \cite{UALKEMPER_1998, KSaha_2013_CS2,KSAHA_2014}. Isomerization during dissociation is also observed in coincidence with certain Auger electrons \cite{JHDEland_2014}. In the case of CO$_2$, the influence of the molecular ion geometry on the relative yields of different fragments has also been observed \cite{DCEOLIN_2004}.

Such studies have largely been done with photon impact, due to the energy selectivity and the favourable cross-section for multi-fold ionization. In contrast, electron impact lacks energy selectivity and generally exhibits a lower cross-sections for inner shell ionization. Moreover, electrons from direct ionization are always present and give rise to uncertainties in the identification of the di-cationic state. Despite these difficulties, the electron impact experiment has advantages in that certain structures observed in Auger electron spectra are not readily produced by photon impact. Moreover, the easy availability of electron beams with energy tuning encourage experiments with Auger electron coincidence under electron impact.

We report here a study of the two-body dissociation dynamics of {CO$_2$}$^{2+}$ under 4~keV electron impact on CO$_2$ with the identification of different electronic states accessed through the C-KLL and O-KLL Auger processes.

\section{Experimental Setup}   
The details of the experimental setup are described elsewhere \cite{PVishnu_2026}. Briefly, it consists of a cylindrical mirror analyzer (CMA) for electron energy analysis, operated in axis-to-axis focusing condition with an entry angle of $42.3 \pm 4^\circ$. It has a resolution of 3\% defines as the full width at 10\% of the peak.  Ions are detected with a single field Wiley-McLaren time-of-flight (ToF) spectrometer. The resolution of the ToF spectrometer, defined in terms of the full width at 50\% of the peak, is 0.5\% at 60~V/cm extraction field. The entire setup is in a vacuum chamber with a base pressure of $2 \times 10^{-9}$ mbar. A continuous electron beam is used as the projectile for the collision, and the target CO$_2$ gas is fed to the chamber through a capillary to form an effusive jet. During the experiment the pressure in the chamber is around $2.6 \times 10^{-6}$ mbar, and the electron beam current is around 0.24~nA. After intersecting the effusive target the projectile beam is dumped into a Faraday cup. A channel electron multiplier (CEM) of diameter 10~mm is used to detect the electrons, and two micro channel plates (MCP) of diameter 80~mm in chevron configuration are used for ion detection. For Auger-electron--ion--ion coincidence experiments, voltages in the CMA is adjusted each time to select a particular electron energy. Signals from the electron detector are amplified, discriminated, and fed to the time-to-digital converter (TDC) to start the clock. Signals from the ion detector are also amplified, discriminated, and fed to the TDC as the stop signals. The ion count rate is 30--40~kHz, the energy-selected electron count rate is 1--2~Hz, and the coincidence rate is 0.3--1~Hz. Ion ToF data is stored in list mode. Ion spectra corresponding to four different energies of C-KLL and O-KLL Auger electrons are collected. Each such experiments is conducted for 100 to 200 hours.


\section{Experimental Observations}

\subsection{Auger Electron Spectra}

\begin{figure}
\centering
\includegraphics[height=0.45\textwidth]{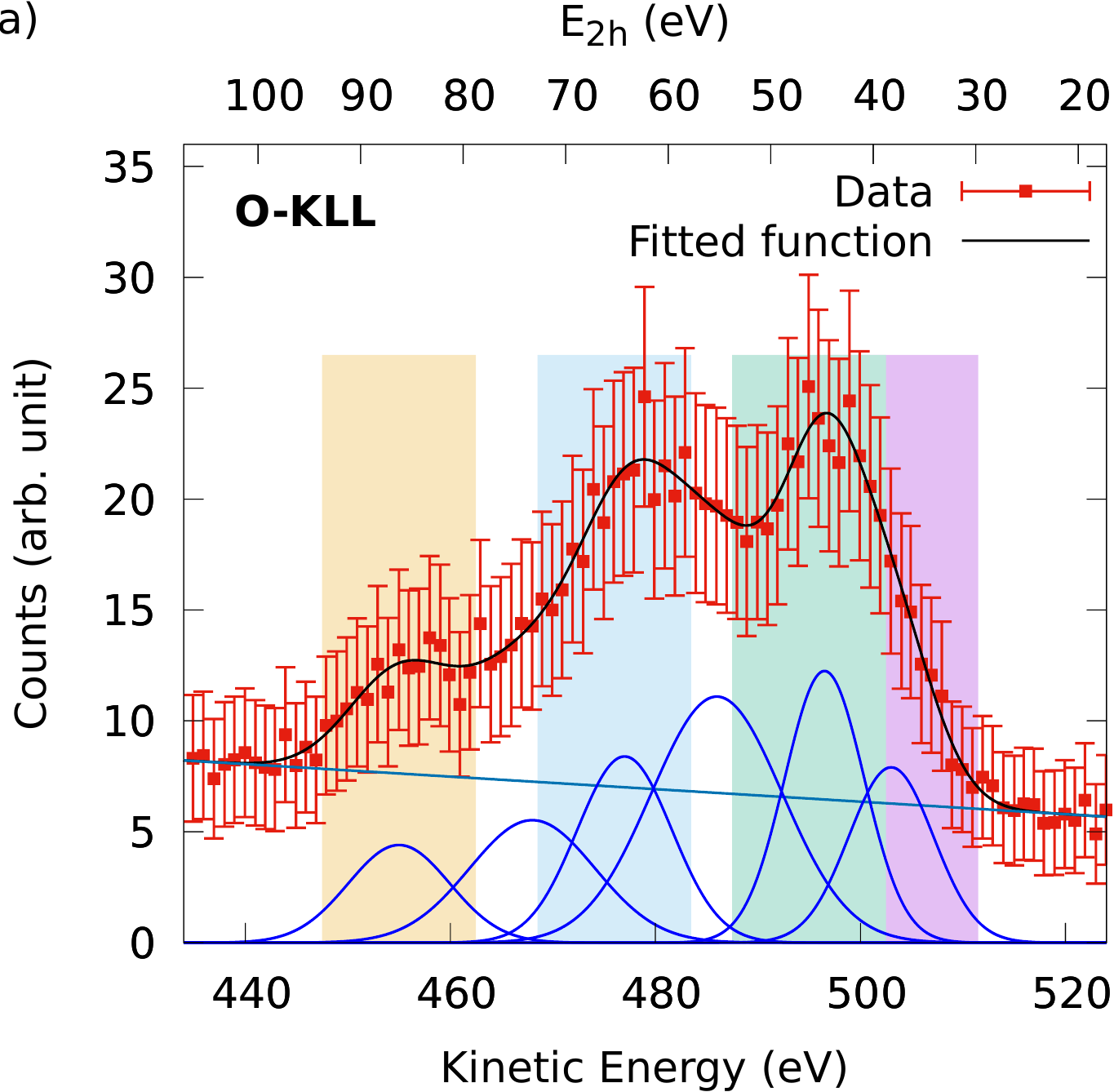}\vspace{10pt}
\includegraphics[height=0.45\textwidth]{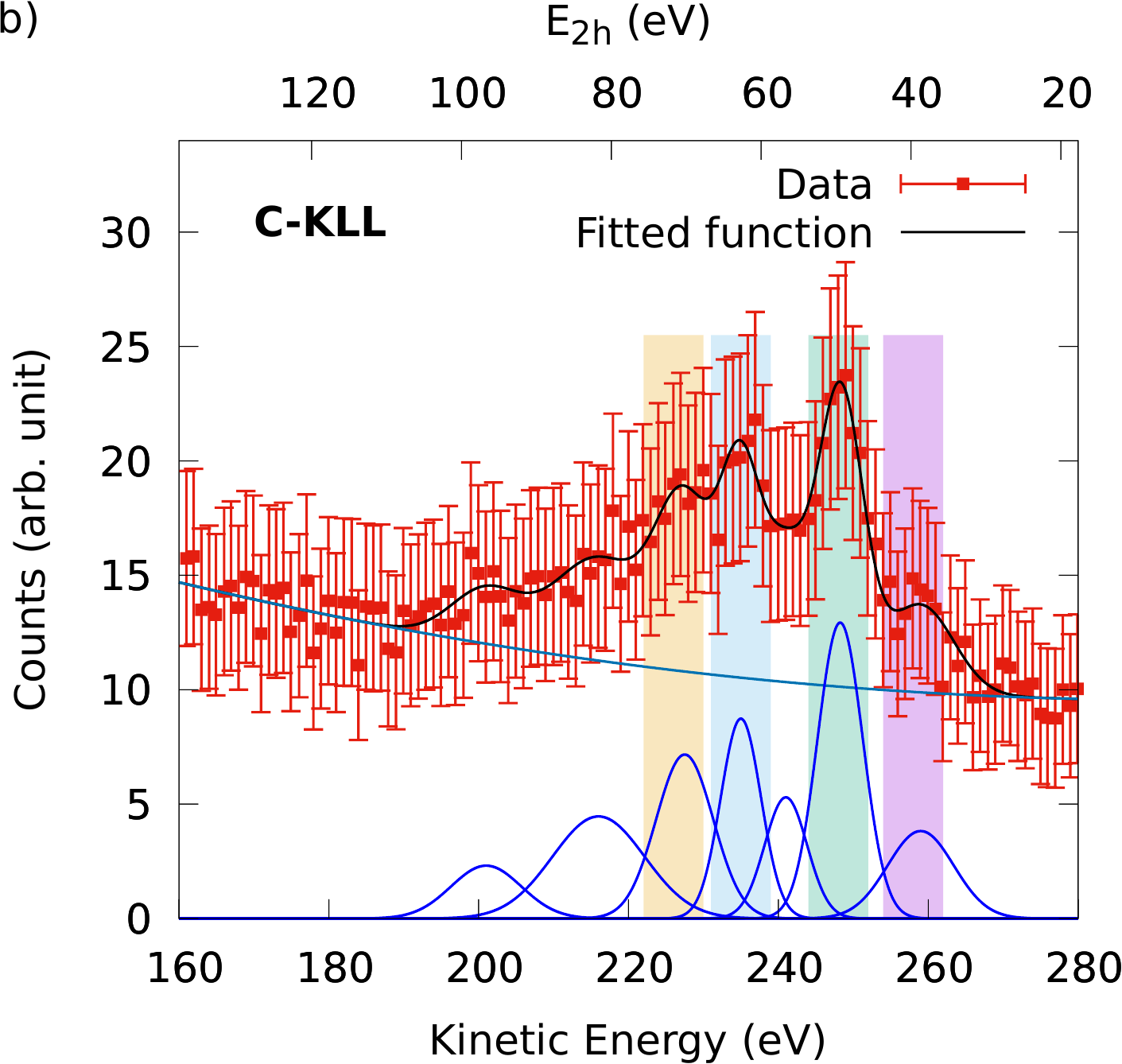}
\caption{\label{fig:auger_spectra} a) O-KLL and b) C-KLL Auger electron spectra obtained under 4~keV electron impact on CO$_2$. Major peaks are identified by a comparison with high resolution spectra from the literature. Spectra are fitted with multiple Gaussian functions for the peaks and a polynomial function for the background. $E_{2h}$ (top axis) is the energy of two-hole excited state of CO$_2^{2+}$. The regions selected for dissociation studies are shaded with different colours.}
\end{figure}

Auger electron spectra are shown in Fig.~\ref{fig:auger_spectra}. The resolution of our spectrometer is not sufficient to resolve all the peaks that seen in the high-resolution spectra reported in the literature \cite{WEModdeman,HILTUNEN_1999}, but the major features are identified by a comparison. The major features are fitted with multiple Gaussian distributions, and the background is fitted to a polynomial function using the Levenberg-Marquardt algorithm. The background primarily comes from electrons produced by direct ionization, which can have continuously varying energies over a wide range. 

The energy associated with the double hole configuration ($E_{2h}$) is an important parameter for identifying the excited state of the transient molecular ion. $E_{2h}$ is obtained by taking the difference between the ionization energy of the inner shell of the atom under consideration (O~1s shell in Fig.~\ref{fig:auger_spectra}a and of C~1s shell in Fig.~\ref{fig:auger_spectra}b) and the kinetic energy of the Auger electron.  C~1s ionization energy is 297.7~eV \cite{MYRSETH_200} while that for O~1s is 541.3~eV \cite{WANG_2021}.  $E_{2h}$ has been shown to be a useful parameter for understanding the properties of di-cations in the case of N$_2$ \cite{EFainelli_1994} and NO \cite{EFainelli_1996} molecules. The same is used here to analyze the dissociation dynamics of {CO$_2$}$^{2+}$.

The contribution from direct ionization and the possibility of various excitations by electron impact limit the ability to identify the di-cation states using the $E_{2h}$ obtained by the method described above. However, the origins of most of the Auger peaks are identified satisfactorily \cite{JAKelber_1981,HansAgren_1981}, and the discrepancies are very few.  

Bands in the electron energy spectra selected for ion-coincidence measurements are highlighted in different colours in Fig. \ref{fig:auger_spectra}. The width of the selected region is set equal to the base width (full width at 10\% of the peak intensity) of the CMA pass function. In the following discussions, we will represent the selected energy region as $E_{2h}\pm \Delta E$, where $\Delta E$ is half of the base width. Following the terminology suggested in reference \cite{WEModdeman}, the major contributions in the $37.3 \pm 7.6$~eV, $46.3 \pm 7.4$~eV, $39.7 \pm 3.9$~eV, and $49.7 \pm 3.7$~eV bands are from KWW transitions. In $65.3 \pm 7.1$~eV, $62.7 \pm 3.5$~eV and $71.7 \pm 3.4$~eV bands, the major contributions are from KWS transitions, and in $86.3 \pm 6.8$~eV band, it is from the KSS transition.

\subsection{Ion Time of Flight Spectra}

\begin{figure}
	\centering
	\includegraphics[height=0.45\textheight]{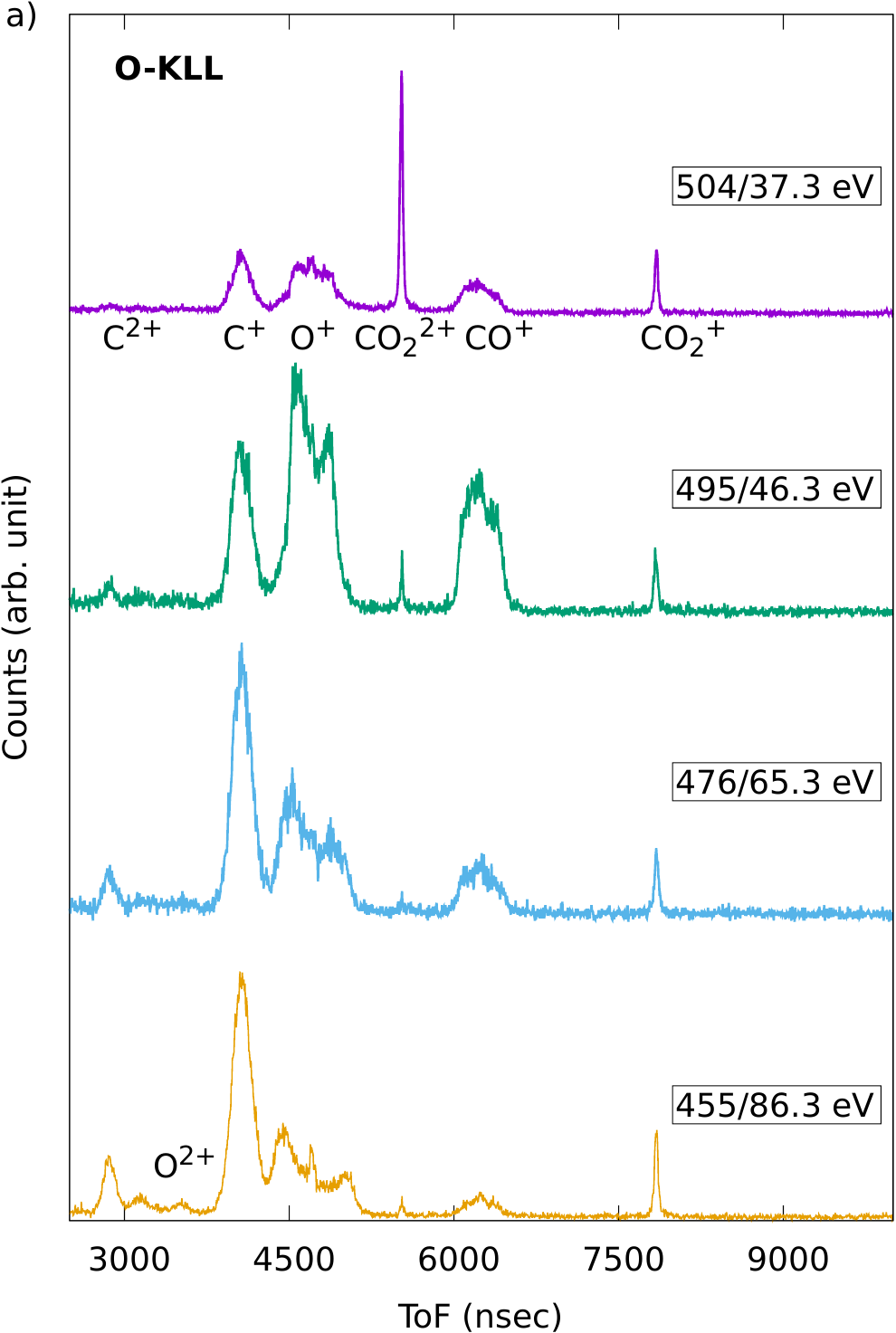}
	\includegraphics[height=0.45\textheight]{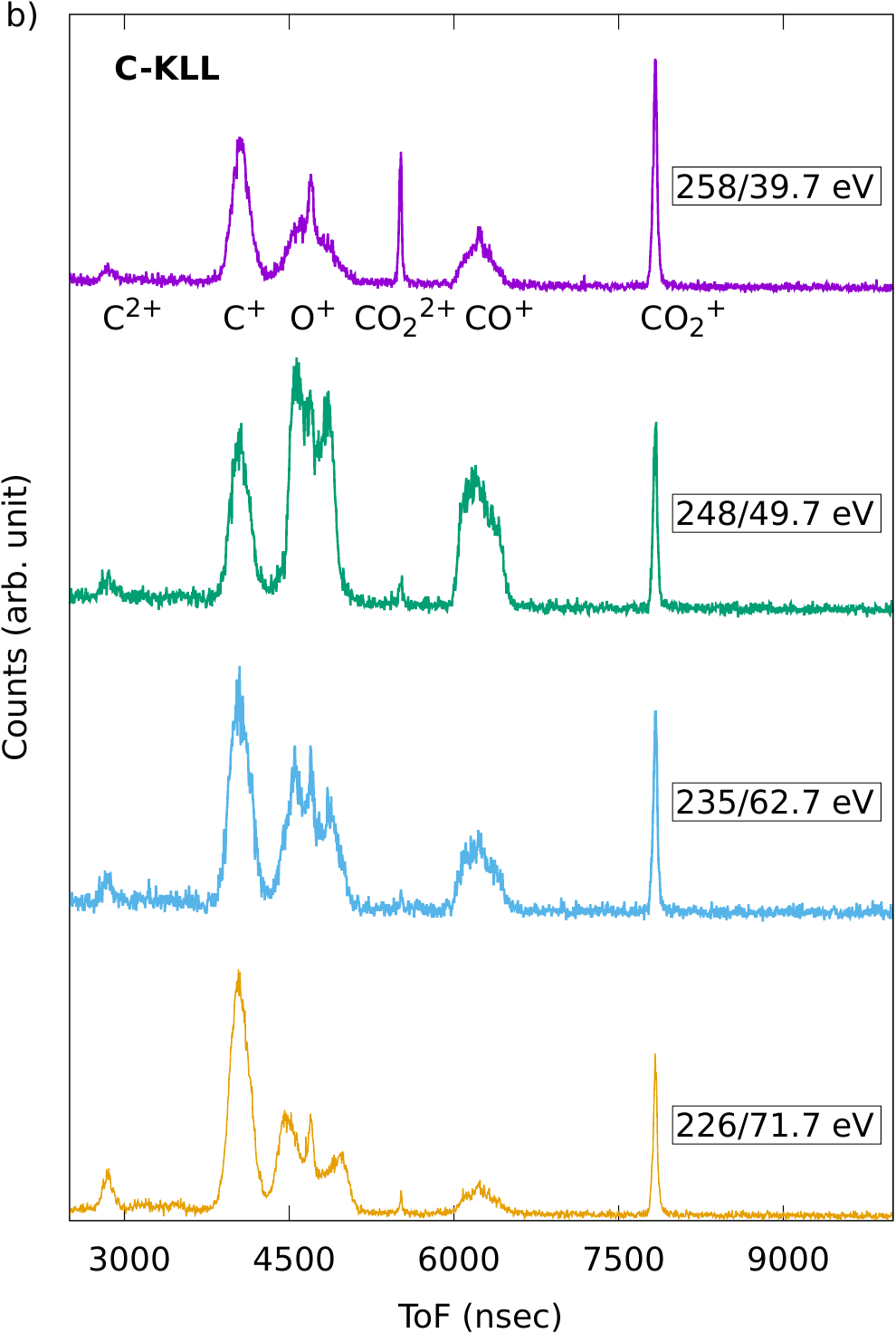}	
	\caption{\label{fig:tof_spectra_hit1} Time of flight spectra of the first ion of each event under different conditions. The central pass energy in the CMA and the corresponding two-hole excitation energy, $E_{2h}$, of the molecular ion is shown for each spectrum. (a) for O-KLL transitions (b) for C-KLL transitions.}
\end{figure}

ToF spectra of the first ion from every event recorded in coincidence with different Auger electron energies are shown in Fig. \ref{fig:tof_spectra_hit1}. The central pass energy in the CMA and the corresponding $E_{2h}$ for which the ion spectra were recorded are mentioned in each case. The peaks in the ToF spectra are identified. Relative intensities of the ions differ significantly across the spectra for different $E_{2h}$. The shapes of the peaks of fragmented ions also differ across spectra triggered by different Auger electrons. This indicates differences in kinematics for different excited states.

A qualitative measure of the probability of dissociation can be had by comparing the area under the peak of the fragment ions relative to the area under the peak of the undissociated ion (CO$_2$$^{2+}$).  Reliable branching ratios are difficult to establish, as the fragment ions are subject to kinematic discrimination, due to the limitations imposed by the extraction field and detector size. Stable CO$_2$$^{2+}$ is observed with intensity comparable to fragment ions only for low $E_{2h}$ (i.e.\ when a high kinetic energy Auger electron is selected). For higher $E_{2h}$ (i.e.\ lower Auger energy), the fragmented ion signal dominates over the stable molecular ion signal.  Furthermore, complete dissociation (i.e. formation of three fragments as opposed to a diatomic cation, viz.\ CO$^+$) is enhanced when $E_{2h}$ is high.  This trend is common to dissociation triggered by both C-KLL and O-KLL Auger processes. A similar trend has been observed for CS$_2$ under photon excitation \cite{KSaha_2013_CS2,UALKEMPER_1998}. The doubly ionized atomic ion, C$^{2+}$, was observed for all selected Auger energies, while a noticeable amount of O$^{2+}$ was observed only when the $E_{2h}$ values are high, around 86.3~eV.  

Contrary to the expectation for the normal Auger process, which is necessarily accompanied by double ionization, we observe the CO$_{2}$$^{+}$ peak ion in all ToF spectra. The CO$_{2}$$^{+}$ ion possibly arises from direct ionization, which results in a continuum electron spectrum spanning a wide range, including the region where the Auger electrons are found. These electrons can appear as false contributors to the selected Auger energy window, thereby triggering the detection of CO$_{2}$$^{+}$ ion. The ratio of the yield of continuum electrons to Auger electrons is higher in the case of C-KLL excitations than O-KLL excitations. Hence the CO$_{2}$$^{+}$ peak appears to be stronger for the C-KLL coincidence compared to the O-KLL coincidences. Another point to be noted is that although CO$_{2}$$^{2+}$ ions can be formed by direct double ionization, i.e. by non-Auger processes, the cross-section for the former is about two orders of magnitude lower than for single ionization. Hence the direct double ionization contribution is neglected.

\section{Analysis of the two-body dissociation of CO$_{2}^{2+}$}

\begin{figure*}
	\centering	
	\includegraphics[height=0.32\textheight]{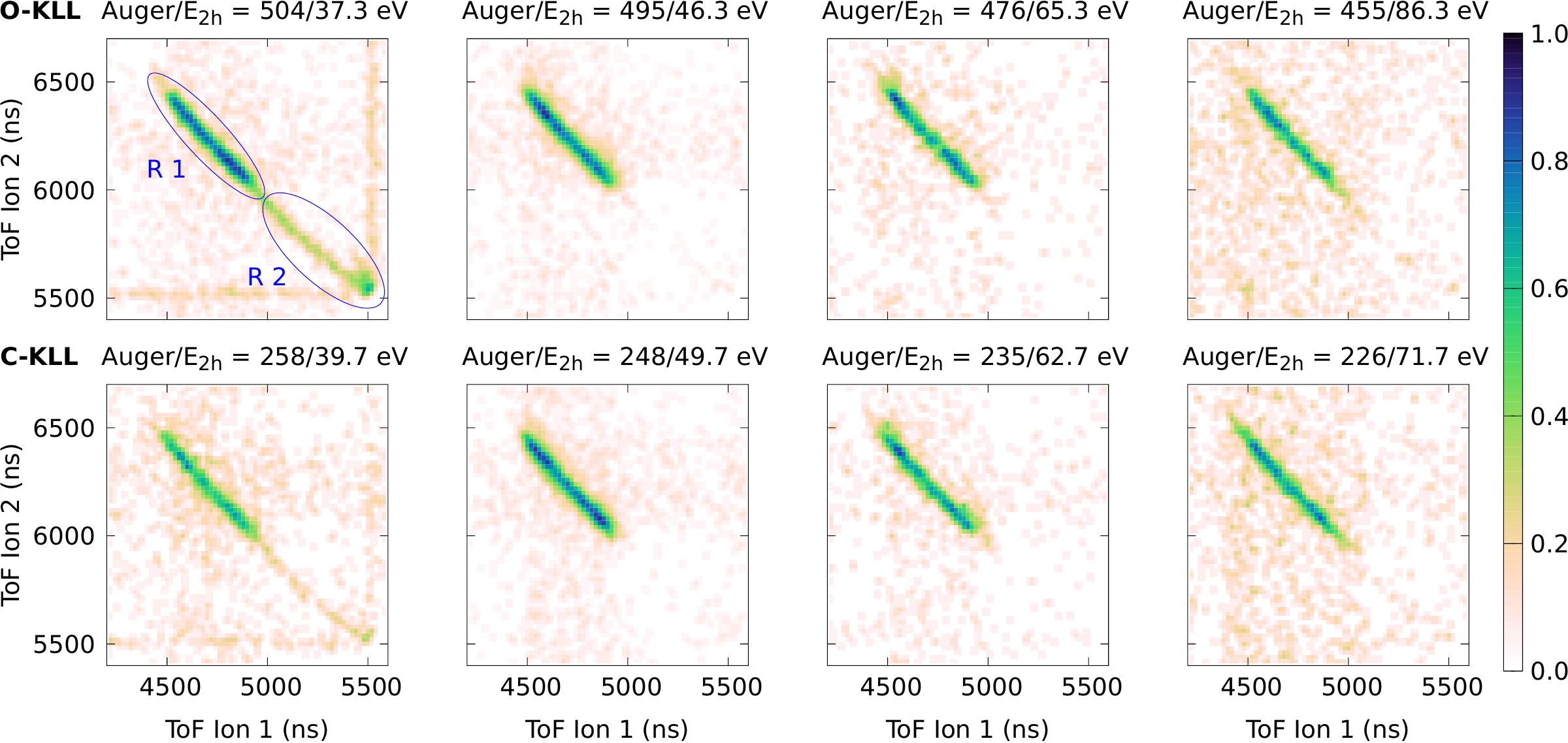}	
	\caption{\label{fig:tof12_COp_Op} Time-of-flight coincidence spectra of the first and second ions resulting from different Auger excitations. The central pass energy of the electrons and the corresponding value of $E_{2h}$ are shown for each spectrum. The intensity plots is shown normalized to peak value in each case.}
\end{figure*}

A detailed analysis of dissociation dynamics can be done by examining the ion-ion coincidence ToF spectra. With the help of coincidence spectra, dissociation of {CO$_2$}$^{2+}$ into two and three fragments is identified. Here we focus on the two-body dissociation channel leading to the formation of CO$^{+}$, O$^{+}$. The observed ion-ion coincidence map is shown in Figure \ref{fig:tof12_COp_Op} for various values of $E_{2h}$ for O-KLL and C-KLL excitations.

This dissociation channel is observed in coincidence with all of the Auger electron energies that we have studied for $E_{2h}$ between 29.7~eV and 93.1~eV for O-KLL and 35.8~eV and 75.1~eV for C-KLL excitations. It has been shown using the photoion-photoion coincidence method that the threshold for the formation of this channel is around 39.2 eV \cite{TMasuoka_1994}. However, it has been reported later \cite{SlatteryAndrewE_2005} that, indirect double photoionization, where an excited oxygen atom and CO$^+$ are initially created, and the former then undergoes autoionization to form O$^+$, has a threshold of 35.6~eV or lower. In the present work the limited resolution only allows us to state that the lower threshold is between 29.7~eV and 44.9~eV, which is consistent with the available reports \cite{SlatteryAndrewE_2005, TMasuoka_1994}.

The shape and slope of an island in the coincidence ToF spectra formed by an ion pair are used to understand the dissociation dynamics of the molecular ion \cite{Eland_1987, Eland_1991, Eland_1992, MLavollee_1992}. A typical two-body dissociation into singly charged ions results in an island with a slope of $-1$. Such a prominent island is observed in all cases (region marked as R1 in Figure \ref{fig:tof12_COp_Op}) with a slope of $-1$, which is from the dissociation of {CO$_2$}$^{2+}$ into CO$^+$ and O$^+$. The coincidence map shows an weak tail-like feature along with the main island (marked as R2 in Figure \ref{fig:tof12_COp_Op}) for $E_{2h}$ ranges $37.3 \pm 7.6$~eV  and $39.7 \pm 3.9$~eV. The additional feature begins from the main island, leading to a point in the diagonal of the coincidence map with a V-shaped feature near the diagonal line. The point where the feature can meets the diagonal line corresponds to the ToF of {CO$_2$}$^{2+}$ on both axes. 

\subsection{Metastable States}
The tail-like and V-shaped features have been identified in previous electron impact studies \cite{TianCechan_1998,VSharma_2007} and interpreted to be from the dissociation of the metastable {CO$_2$}$^{2+}$, but without identifying the possible electronic states for the same.  A band of metastable states from 38.7~eV to 41~eV above the ground state of neutral {CO$_2$} was observed in a previous photon impact study \cite{SlatteryAndrewE_2005}. A theoretical study of the excited states of {CO$_2$}$^{2+}$ in the C$_{2v}$ geometry also indicates a dip in the potential energy (PE) curve, suggesting metastability in this band \cite{ZhangDongwen_2013}.

We find signatures of metastable {CO$_2$}$^{2+}$ for O-KLL $E_{2h} = 37.3 \pm 7.6$~eV and C-KLL $E_{2h} = 39.7 \pm 3.9$~eV transitions.  Due to the constant $\Delta E/E$ characteristic of the electron spectrometer, the energy pass is much narrower in the C-KLL range than in the O-KLL range.  Hence the range of $E_{2h}$ over which the metastable states are formed is better identified from the C-KLL triggered experiment, and they lie between 35.8~eV and 43.6~eV.  A weak metastable signal is visible even for the O-KLL $E_{2h} = 46.3 \pm 7.4$~eV band, and is possibly because it overlaps with the lower $E_{2h}$ band.

The lifetime of the metastable state can be found by following the prescription in previous studies \cite{VSharma_2007,FIELD_1993}, under the assumption that there is a single mean lifetime and the probability for detection of ions is the same irrespective of their initial velocity. These conditions are reasonably satisfied in the present experiment, since the spectrometer is capable of collecting all ions up to an energy of 5.3~eV/$q$ without any kinematical discrimination.  Since the statistics for the C-KLL case are poorer than for the O-KLL case, the lifetime is obtained only in the latter case and is found to be $4.5 \pm 0.6~\mu$s. Several metastable states have been reported for {CO$_2$}$^{2+}$ over a range between 0.9 and 21.6 microseconds \cite{FIELD_1993,VSharma_2007}. Better state selection may enable precise determination of the lifetimes of individual metastable states. It is clear from the present study that metastable states that dissociate via CO$^+$, O$^+$ are present only in the low-lying excited states of {CO$_2$}$^{2+}$.


\subsection{Kinetic Energy Release Distribution}

\begin{figure}
	\centering
	\includegraphics[width=0.5\textwidth]{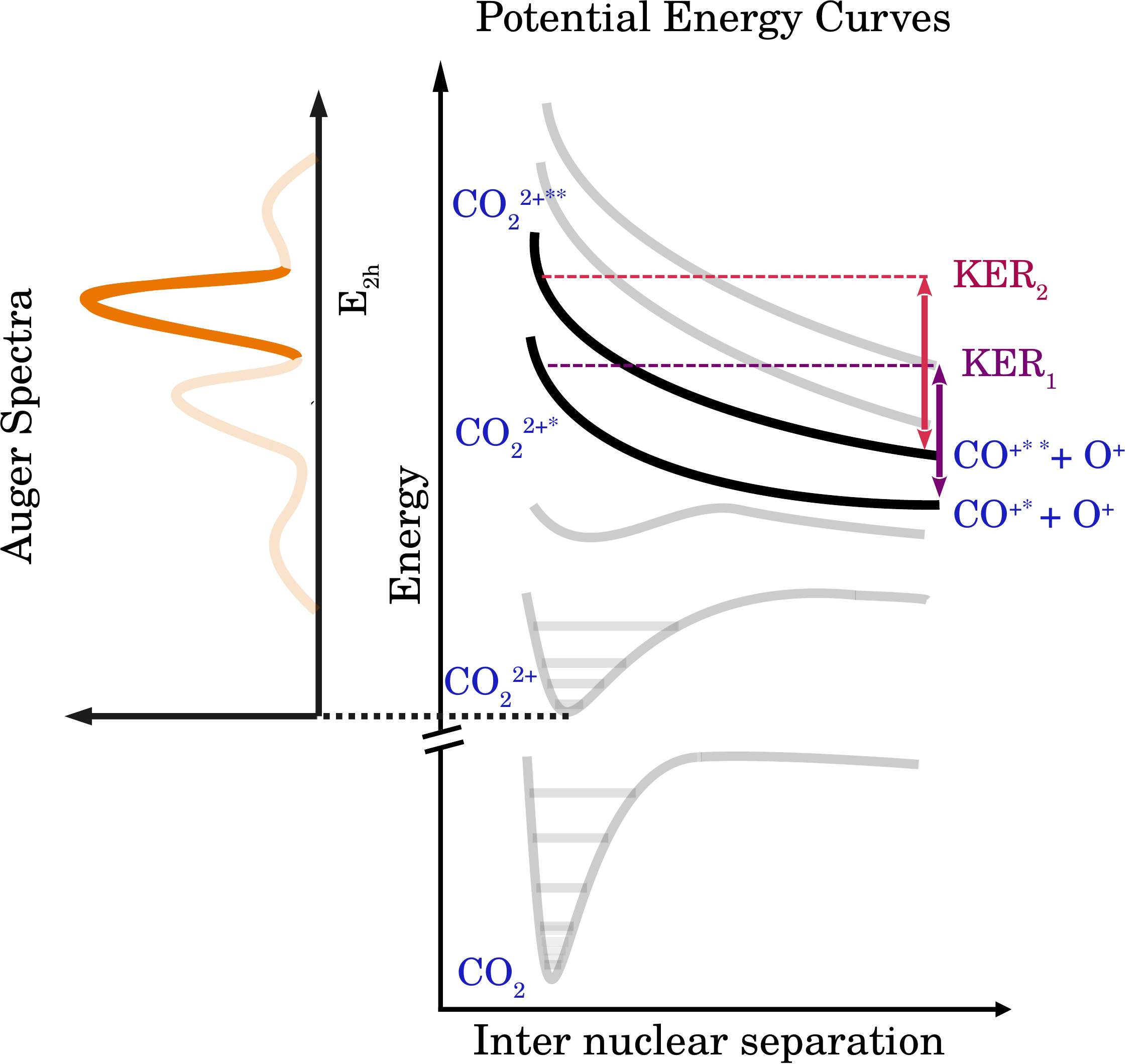}
	\caption{\label{fig:schematic_intro} A schematic representation of the state-to-state mapped study in the dissociation dynamics of the molecular ion.}
\end{figure}

Dissociation dynamics can be studied in detail via the kinetic energy of the fragments. Their sum, called kinetic energy release (KER) and its distribution (KERD) \cite{NeumannN_2010,VSharma_2007,SSumit_2022_p} in conjunction with the knowledge of the excited electronic state of the di-cation, based on the Auger electron energy, can be used for a state-to-state mapped study of dissociation dynamics. The overall scheme is shown in Fig.~\ref{fig:schematic_intro}.

In the present set-up, the KERD cannot be obtained experimentally; only the component of the momentum along the ToF axis ($P_{||}$) for each ion in the pair can be obtained. Methods have been developed in the past to generate the KERD from ToF spectra \cite{Alberti_2005, Fang_2012, Ngai_2024}. These involve a least squares fit (with or without regularization) of the basis functions in the ToF domain. The basis functions are obtained from simulations corresponding to different energy values. However, the basis functions are overlapping, resulting in large uncertainty in the fitting to experimental data, especially when the statistics and the resolution are moderate. 

We have developed a method to obtain the KERD from the correlated $P_{||}$ distribution of ion pair without any fitting.  A detailed description of the method can be found elsewhere \cite{P_2026b}.  Isotropy in the momentum distribution of ions is assumed while deriving the KERD. The momentum distribution is treated as arising from concentric shells of different radii in momentum space.  The projected area of each shell onto each bin of the $P_{||}$ distribution is extracted. Events are assumed to be uniformly distributed over a given shell, but the total number on each shell is not the same and is determined from the experimental data. This generates the complete momentum distribution for an ion. Then, by applying kinematic considerations inherent to a two-body dissociation, KERD of the dissociation channel is obtained.

\begin{figure*}
\centering
	\includegraphics[height=0.8\textwidth]{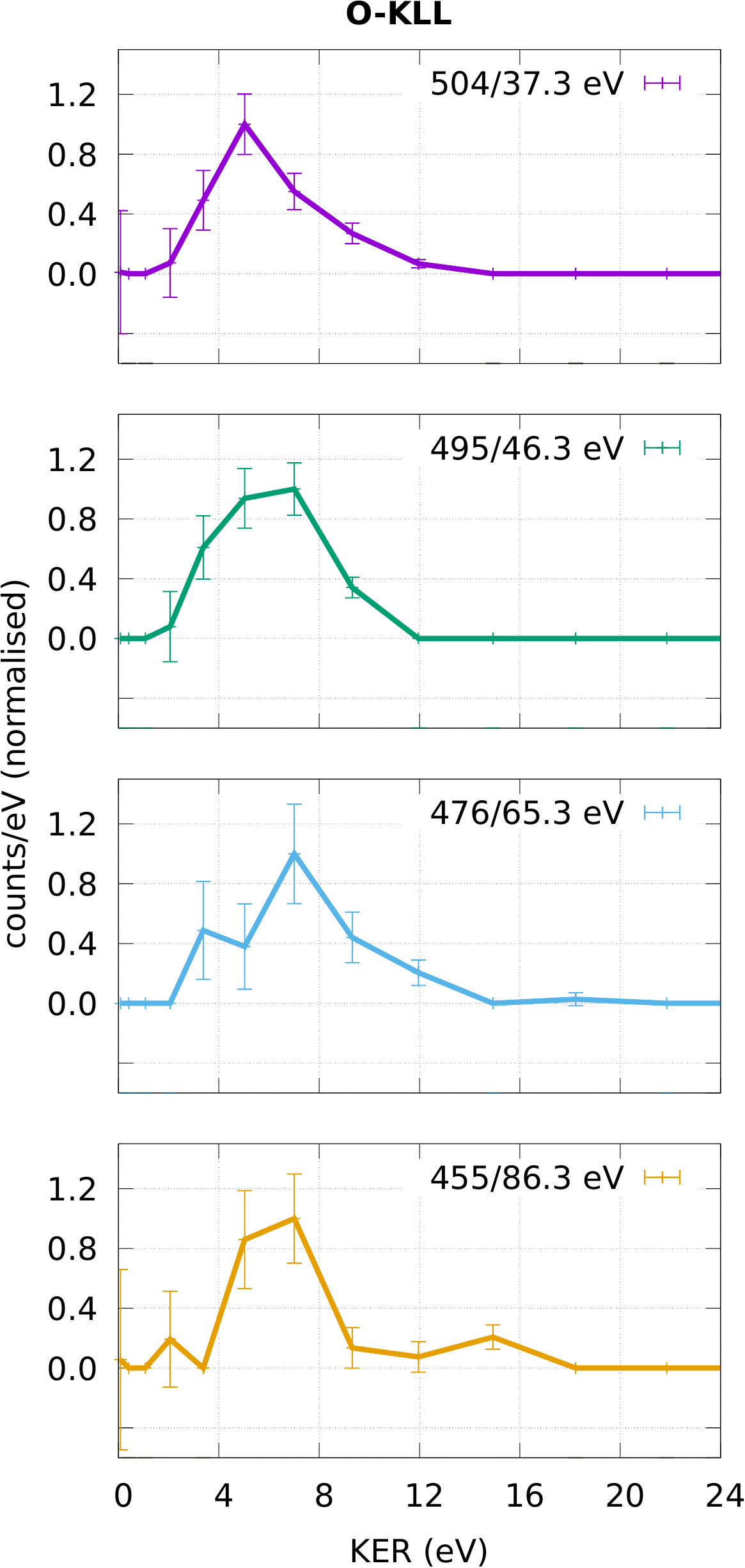}
	\includegraphics[height=0.8\textwidth]{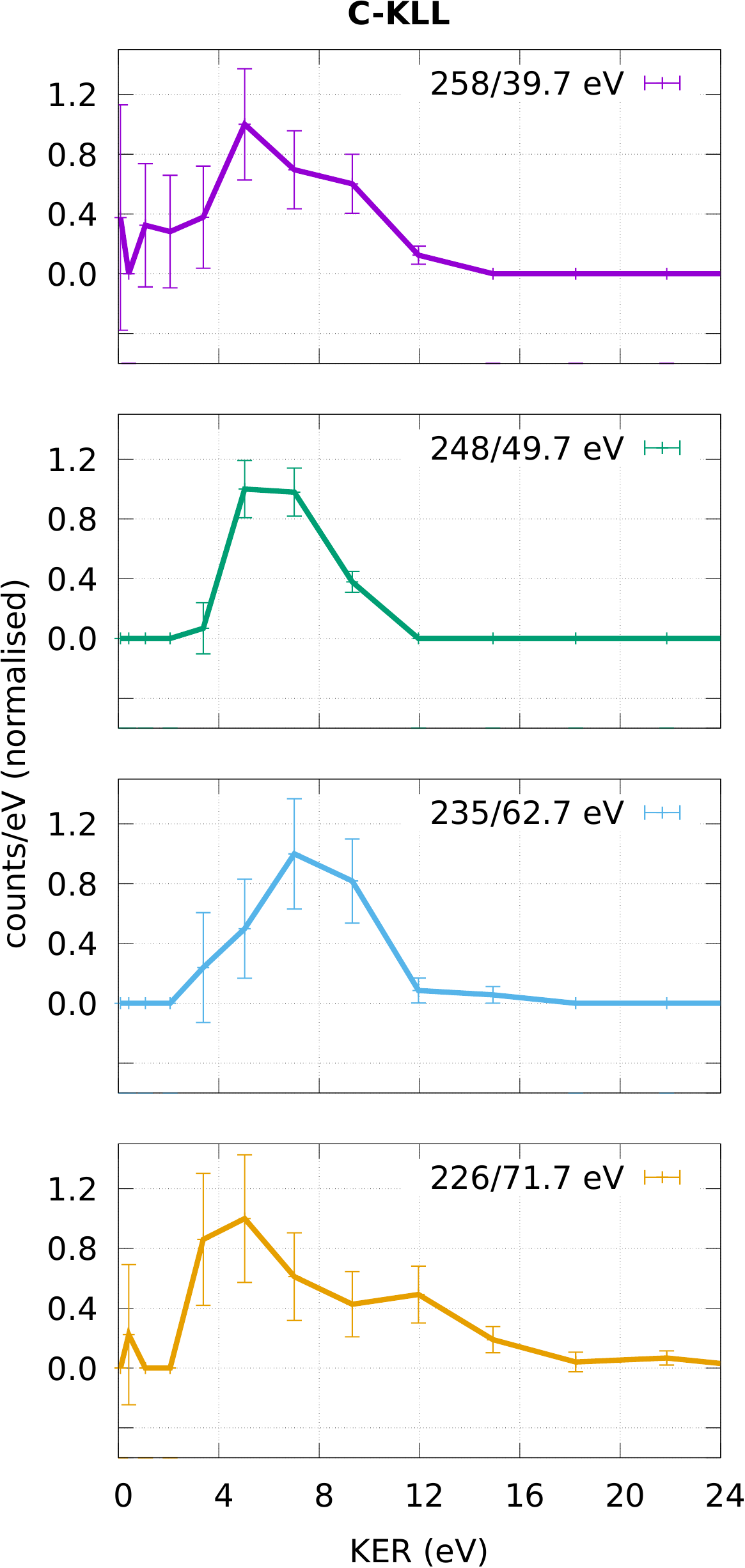}
\caption{\label{fig:KERD_COp_Op_504eV} Derived KERD for different Auger electron energy (or $E_{2h}$) selections. Left panel: for O-KLL excitations. Right panel: for C-KLL excitations. The central pass energy in the CMA and corresponding $E_{2h}$ for each case is shown in the graph legend. Error bars show statistical errors.}
\end{figure*}

The derived KERDs for O-KLL and C-KLL excitations are shown in Fig.~\ref{fig:KERD_COp_Op_504eV}. We see, by and large, that the KERD broadens or the peak shifts to higher values as $E_{2h}$ increases. The trend is similar for O-KLL excitations and C-KLL excitations. The mean KER increases with increasing $E_{2h}$ from 6.0~eV to 7.5~eV for O-KLL excitations, and from 6.4~eV to 8.3~eV for C-KLL excitations.

For O-KLL excitations, the KERD associated with the lowest $E_{2h}$  ($37.3 \pm 7.6$~eV) has a peak near 5~eV with a relatively narrow distribution. For $E_{2h} = 46.3 \pm 7.4$~eV, the peak shifts towards 7~eV. Further, for $E_{2h} = 65.3 \pm 7.1$~eV the KERD is even broader with an additional feature near 3.4~eV. For $E_{2h} = 86.3 \pm 6.8$~eV, there is an additional peak near 15~eV along with the primary peak at 7~eV.

For C-KLL excitations, the KERDs are fairly similar to those involving O-KLL excitation. In the case of $E_{2h} = 39.7 \pm 3.9$~eV obtained under C-KLL excitation, the peak of the KERD is around 5~eV, but with a relatively broader distribution compared to that for O-KLL excitation at nearly the same $E_{2h}$ value. The counts near and below 1~eV are most likely due to noise. The KERD for $E_{2h} = 49.7 \pm 3.7$~eV is narrower compared to that for $E_{2h} = 39.7 \pm 3.9$~eV. Further increasing the selected $E_{2h}$ to $62.7 \pm 3.5$~eV shifts the peak of the KERD to around 7.0~eV. For $E_{2h} = 71.1 \pm 3.4$~eV, the obtained KERD is broad, extending up to 15~eV, with features around 5~eV and 12~eV; the 12~eV feature is observed only in this case.   

\subsection{Identification of excited states and dissociation limits}

\begin{table*}
\caption{\label{tab:states} Selected Auger energy range in the present work and possible Auger peaks and di-cationic states in the selected range from a high resolution spectra \cite{WEModdeman,HansAgren_1981}. The KER values and the corresponding dissociation limits for different excited states are tabulated. The calculated dissociation limits that are lower than the lowest dissociation limit (33.08~eV) are not considered. The reported theoretically obtained dissociation limits \cite{ZhangDongwen_2013} within each obtained range are shown in the last column. All energy values are in eV.}

\begin{tabularx}{1.0\textwidth}{|p{2.1cm}|p{2.4cm}|p{2.7cm}|p{1.7cm}|p{2.1cm}|X|}
\hline
Auger energy and $E_{2h}$ range & Peaks from high-res spectra \cite{WEModdeman} & Dominant final states \cite{HansAgren_1981} & Peak and Range of KERD & Range of dissociation limits & O$^+$ state, CO$^+$ state; dissociation limit\cite{ZhangDongwen_2013}\\
		\hline
		504 $\pm$ 7.6 \newline (37.3 $\pm$ 7.6) 
		&
		\makebox{A-2 [511.3(3)]} 
		\makebox{B-1$'$ [503.4]}
		\makebox{B-1 [501.9(3)]} 
		\makebox{B-2 [498.3(5)]}
		\makebox{B-3 [497.0(3)]}
		& 
		\makebox{1${\pi^{-2}}_g$  $^1 \Delta _g$} \newline
		\makebox{1${\pi^{-2}}_g$ $^1 \Sigma _g$} \newline
		\makebox{3${\sigma^1}_u 1{\pi^3}_g$ $^{1,3}\Pi_u$} \newline
		\makebox{4${\sigma^1}_g 1{\pi^3}_g$ $^{1,3}\Pi_g$}
		& {5.0} $^{+4.3}_{-3.0}$ & 33.08 -- 42.9 & 
		$^4$S$_u$, X$^2{\Sigma^+}$; 33.08
		\newline
		$^4$S$_u$, A$^2\Pi$ ; 35.78
		\newline
		$^2$D$_u$, X$^2\Sigma^+$; 36.46
		\newline
		$^2$P$_u$, X$^2\Sigma^+$; 38.13
		\\
		\hline
		495 $\pm$ 7.4 \newline (46.3 $\pm$ 7.4) 
		&
		\makebox{B-1 [501.9(3)]} 
		\makebox{B-2 [498.3(5)]}
		\makebox{B-3 [497.0(3)]}
		\makebox{B-5 [493.3(3)]} 
		\makebox{B-6 [488.6(4)]}
		& 
		\makebox{1${\pi^{-2}}_g$  $^1 \Delta _g$} \newline \makebox{1${\pi^{-2}}_g$ $^1 \Sigma _g$} \newline
		\makebox{3${\sigma^1}_u 1{\pi^3}_g$ $^{1,3}\Pi_u$} \newline
		\makebox{4${\sigma^1}_g 1{\pi^3}_g$ $^{1,3}\Pi_g$}\newline
		\makebox{1${\pi^{-2}}_u$ $^1\Delta_g$} \newline
		\makebox{1${\pi^3}_u 1{\pi^3}_g $ $^1\Sigma_u$} \newline
		\makebox{3${\sigma^{-2}}_u$ $^1\Sigma_g$} \newline
		\makebox{4${\sigma^1}_g 3{\sigma^1}_u$ $^1\Sigma_u$} \newline
		\makebox{1${\pi^{-2}}_u$ $^1\Sigma_g$} \newline
		\makebox{3${\sigma^1}_u 1{\pi^3}_u$ $^1\Pi_g$} \newline
		\makebox{4${\sigma^1}_g 1{\pi^3}_u$ $^1\Pi_u$} 
		& $7.0^{+2.3}_{-5.0}$ & 33.08 -- 51.7 & 
		$^4$S$_u$, X$^2{\Sigma^+}$; 33.08
		\newline
		$^4$S$_u$, A$^2\Pi$ ; 35.78
		\newline
		$^2$D$_u$, X$^2\Sigma^+$; 36.46
		\newline
		$^2$P$_u$, X$^2\Sigma^+$; 38.13 
		\\
		\hline
		476 $\pm$ 7.1 \newline (65.3 $\pm$ 7.1) 
		&
		\makebox{C-1 [479.7(5)]}
		\makebox{C-4 [472.6(5)]}
		\makebox{C-6 [469.8(8)]}
		
		&
		\makebox{2${\sigma^1}_u 1{\pi^3}_u$ $^1\Pi_g$} \newline
		\makebox{2${\sigma^1}_u 4{\sigma^1}_g$ $^1\Sigma_u$} \newline
		\makebox{2${\sigma^1}_u 3{\sigma^1}_u$ $^1\Sigma_g$} \newline
		\makebox{3${\sigma^1}_g 4{\sigma^1}_g$ $^1\Sigma_g$} \newline
		\makebox{3${\sigma^1}_g 3{\sigma^1}_u$ $^1\Sigma_u$}
		& $7.0^{+5.0}_{-3.6}$ & 46.2 -- 69.0 & -----	 \\  	
		\hline
		455 $\pm$ 6.8 \newline (86.3 $\pm$ 6.8) 
		& 
		\makebox{D-2 [450.8(8)]}	
		& \makebox{2${\sigma^{-2}}_u$ $^1\Sigma_g$} 
		\newline
		\makebox{3{${\sigma^{-2}}_g$ $^1\Sigma_g$}} \newline
		\makebox{3${\sigma^1}_g 2{\sigma^1}_u$ $^1\Sigma_u$}  
		& $7.0^{+7.9}_{-2.0}$  & 64.6 -- 88.1 & -----	\\
		\hline
		258 $\pm$ 3.9 \newline (39.7 $\pm$ 3.9) 
		& 
		\makebox{B-1$'$ [259.7]}
		\makebox{B-1 [258.3(2)]} 
		\makebox{B-2 [254.2(4)]}
		&
		\makebox{1${\pi^{-2}}_g$ $^1\Delta_g$}
		\newline
		\makebox{1${\pi^{-2}}_g$ $^1\Sigma_g$}
		\newline
		\makebox{3${\sigma^1}_u 1{\pi^3}_g$ $^{1,3}\Pi_u$}
		& $5.0^{+7.0}_{-3.9}$ & 33.08 -- 42.5  &
		$^4$S$_u$, X$^2{\Sigma^+}$; 33.08
		\newline
		$^4$S$_u$, A$^2\Pi$ ; 35.78
		\newline
		$^2$D$_u$, X$^2\Sigma^+$; 36.46 
		\newline
		$^2$P$_u$, X$^2\Sigma^+$; 38.13 		
		\\
		\hline 
		248 $\pm$ 3.7 \newline (49.7 $\pm$ 3.7) 
		&
		\makebox{B-4 [251.7(2)]}
		\makebox{B-5 [249.6(3)]}
		\makebox{B-6 [244.1(5)]} 
		&
		\makebox{3${\sigma^{-2}}_u$ $^1\Sigma_g$}
		\makebox{1${\pi^{-2}}_u$ $^1\Delta_g$ $^1\Sigma_g$}
		\makebox{4${\sigma^1}_g 3\sigma^1_u$ $^1\Sigma_u$}
		\makebox{1${\pi^{-2}}_u$ $^1\Sigma_g$}
		\makebox{3${\sigma^1}_u 1{\pi^3}_u$ $^1\Pi_g$}
		\makebox{4${\sigma^1}_g 1{\pi^3}_u$ $^1\Pi_u$} 
		& $5.0^{+4.3}_{-1.6}$ & 36.7 -- 50.0  & 
		$^2$D$_u$, X$^2\Sigma^+$; 36.46
		\newline
		$^2$P$_u$, X$^2\Sigma^+$; 38.13
		\\
		\hline
		235 $\pm$ 3.5 \newline (62.7 $\pm$ 3.5) 
		& 
		\makebox{C-2 [235.2(5)]}
		\makebox{C-3 [231.5(5)]} &
		\makebox{2${\sigma^1}_u 1{\pi^3}_u$ $^1\Pi_g$}
		\makebox{3${\sigma^1}_g 4{\sigma^1}_u$ $^1\Sigma_u$}
		\makebox{2${\sigma^1}_u 4{\sigma^1}_g$ $^1\Sigma_u$}
		\makebox{2${\sigma^1}_u 3{\sigma^1}_u$ $^1\Sigma_g$}
		\makebox{3${\sigma^1}_g 4{\sigma^1}_g$ $^1\Sigma_g$} 
		& $7.0^{+5.0}_{-3.6}$  & 47.2 -- 62.8 & ----- \\
		\hline
		226 $\pm$ 3.4 \newline (71.7 $\pm$ 3.4) 
		&
		\makebox{C-5 [228.4(6)]} &
		\makebox{1$\pi^{-2}_u$ $^1\Delta_g$} 
		& $5.0^{+9.9}_{-1.6}$ & 53.4 -- 71.7 & ----- \\
		\hline				  
	\end{tabularx} 

\end{table*}

The electronic state of the di-cation for the selected Auger energy bands, the peak position the derived KERD and its extent (the region between 10\% of the peak on either side) are tabulated in Table~\ref{tab:states}. The possible Auger transitions within the bands are identified on the basis of published high-resolution spectra \cite{WEModdeman}, and some of the possible di-cationic states are identified from computational studies \cite{HansAgren_1981}.  The computed energy of the di-cationic state shows fairly good agreement with experimental results when the final holes are in the valence shells. The corresponding Auger peaks are denoted by B in Table~\ref{tab:states} (following Ref.\cite{WEModdeman}). The match is relatively poor when the final holes are in the inner shells (peaks denoted by C and D in Table~\ref{tab:states} following Ref.\cite{WEModdeman}). 

In each of the studied cases, the upper limit of the energy of the separated fragments (at the dissociation limit) is determined by subtracting the lowest KER value from the highest $E_{2h}$ value, while the lower limit is determined by subtracting the highest KER value from the lowest $E_{2h}$ value. If the lower dissociation limit obtained from this method is lower than the established lowest dissociation limit of this two-body channel (which is 33.08~eV above the ground state of {CO$_2$}), then such limits are not considered.

The highest energy of the di-cation for which dissociation to the lowest dissociation limit can occur, can be found by pairing the maximum value of KER with the lowest dissociation limit. In di-cations arising from O-KLL excitations, only the excited states within $E_{2h} = 37.3 \pm 7.6$~eV and $46.3 \pm 7.4$~eV can access the lowest dissociation limit. The highest value of KER associated with these energy levels is around $9.3 \pm 1.2$~eV. So, for O-KLL excitations the highest such $E_{2h}$ is 43.0~eV. Similarly, for the di-cations arising from C-KLL excitations, it is found to be around 45.0~eV. So, here, any {CO$_2$}$^{2+}$ at an energy above 45~eV does not dissociate directly to the lowest dissociation limit.

A theoretical investigation \cite{ZhangDongwen_2013} showed that the PE curves for the lowest 14 electronic state of {CO$_2$}$^{2+}$ under C$_{2\nu}$ symmetry are correlated to the four lowest dissociation limits. Most states have a dip of around 1 to 4 eV in the PE curve, indicating the presence of stable or metastable di-cations. The vibrationally excited states are possibly unstable.  Overall, we find a fair match of the experimental $E_{2h}$ ranges and the associated KER with the theoretically obtained states for different Auger transitions \cite{HansAgren_1981} and the corresponding dissociation limits \cite{ZhangDongwen_2013}.

Another previous study on CO$_2$ over a wide range of photon excitation (over 40--100~eV) shows that the maximum value of KER for the CO$^+$, O$^+$ channel increases almost linearly from $\approx$ 6.0~eV to 9.5~eV, then saturates \cite{MasuokaToshio_1996}. In the present case, the range is from 9.3~eV to 15.0~eV across different di-cationic states. The difference might be because the di-cationic states accessed via photoionization differ from those accessed in our study.

The range of dissociation limits identified in the present study suggests that most of the dissociated ions from highly excited states are in an internally excited state that may relax further to the ground state via photon emission, which cannot be identified with the current experimental setup. The range of the values of the KER changes very little as we select higher bands of $E_{2h}$. Such trends can occur in a system where the PE curves have similar shapes over a large range of PE values, but generally higher lying PE curves tend to be steeper. Multiple curve crossings for different groups of PE curves may also explain the observed trend. Specific details can be obtained if PE curves are available over a large energy range.

\section{Conclusion}
Auger-electron-ion-ion coincidence study for the two-body dissociation of {CO$_2$}$^{2+}$, formed by 4~keV electron impact on CO$_2$ was conducted to study the properties of the electronic state of the di-cation. It is found that the electronic states of the di-cation with low excitation($E_{2h} \simeq 37.3$~eV), are relatively stable. Excited states are unstable and dissociate into fragment ions. The probability of the formation of an atomic fragment ion through dissociation increases as the energy of the excited state increases. The trend is the same regardless of whether the O-KLL or the C-KLL Auger process leads to the formation of the di-cation.
 
Metastable states of {CO$_2$}$^{2+}$ are observed via dissociation to CO$^+$, O$^+$ for $E_{2h}$ below 45~eV. Unstable states of {CO$_2$}$^{2+}$ are observed for $E_{2h}$ ranging from 29.7~eV to 93.1~eV. These observations are regardless of whether the excitation involves the O-KLL or C-KLL Auger process.

Even though we have measured only the $P_z$ distribution, we have derived the KERD using certain kinematic properties and assuming isotropy of dissociation. The KERD shows a general trend of shift in the peak or the extent of the distribution towards higher energies as the $E_{2h}$ of the di-cation increases. However, the shift and the extension are small compared to the increase in $E_{2h}$. It indicates that the highly excited di-cations dissociate with product ions in an internally excited state. The highest excitation for which the di-cations can dissociate into the lowest dissociation limit (33.08~eV) is found to be around 45~eV. The maximum value of KER show a trend that differs from that observed in direct photoionization, indicating that different excited states are accessed via different perturbations.

A more detailed analysis, including an investigation of the anisotropy of the fragmented ions, can be performed by measuring the full momentum distribution of the fragments with an imaging detector. Improved resolution of electron energy spectra can identify the di-cationic states precisely in each case.

\section*{Acknowledgment}

Vishnu P acknowledges the award of a fellowship from the Council of Scientific and Industrial Research, India, and the \mbox{Dr.\ V. S. Patankar} dissertation fellowship from the Department of Physics, IISER Pune.

Copyright (2026) Vishnu P and Bhas Bapat. This article is distributed under a Creative Commons Attribution-NonCommercial-NoDerivs 4.0 International (CC BY-NC-ND) License. https://creativecommons.org/licenses/by-nc-nd/4.0/



\bibliography{co2_2p_dissoc}
\bibliographystyle{alphaurl}

\end{document}